\documentclass[conference]{IEEEtran}

\usepackage{cite}
\usepackage{amsmath,amssymb,amsfonts}
\usepackage{algorithmic}
\usepackage{graphicx}
\usepackage{textcomp}
\usepackage{xcolor}
\usepackage[colorlinks,urlcolor=black,linkcolor=black,citecolor=black]{hyperref}
\usepackage{array}
\usepackage{flushend}

\usepackage[]{fancyhdr}
\usepackage{lastpage}

\def\BibTeX{{\rm B\kern-.05em{\sc i\kern-.025em b}\kern-.08em
    T\kern-.1667em\lower.7ex\hbox{E}\kern-.125emX}}

\begin{document}

\pagestyle{fancy}
\fancyfoot{} 
\fancyfoot[C]{Preprint from Proceedings of
2026 IEEE International Conference on eScience, https://10.1109/eScience70237.2026.00033}
\renewcommand{\headrulewidth}{0pt} 

\fancypagestyle{firststyle}
{
  \fancyfoot{} 
  \fancyfoot[C]{Preprint from Proceedings of
2026 IEEE International Conference on eScience, https://10.1109/eScience70237.2026.00033}
\renewcommand{\headrulewidth}{0pt} 
}

\title{Research Software Phases and Types of RSEs}

\author{\IEEEauthorblockN{Daniel S. Katz}
\IEEEauthorblockA{
\textit{NCSA \& CS \& iSchool}\\
\textit{Univ. of Illinois Urbana-Champaign}\\
Urbana, IL, USA \\
ORCID: 0000-0001-5934-7525 \vspace{-1.0cm} }
\and
\IEEEauthorblockN{Suditi Chand}
\IEEEauthorblockA{\textit{Institute of Satellite Geodesy \& Inertial Sensing} \\
\textit{German Aerospace Center (DLR)}\\
Bremen, Germany \\
ORCID: 0009-0002-3373-226X \vspace{-1.0cm} }
\and
\IEEEauthorblockN{Anshu Dubey}
\IEEEauthorblockA{\textit{RIKEN}\\
\textit{Center for Computational Science} \\
Kobe, Hyogo, Japan\\
ORCID: 0000-0003-3299-7426 \vspace{-0.5cm} }
}

\maketitle
\thispagestyle{firststyle}

\begin{abstract}
This paper proposes a model to define the major evolutionary stages of research software projects, examines three software projects as case studies to validate the model, and shows that different developer skills (and sometimes, different developers), specifically, research programmer, software developer, user/developer, and collaborating developer, are important to have involved at the different stages of the proposed model. Research software, which is essential to most research today, is generally developed by researchers themselves, who are not professional software engineers or research software engineers (RSEs), in part because scholarly researchers are seldom rewarded for developing or maintaining research software. However, some research software is developed and maintained by RSEs, particularly open-source research software that has relatively larger user and contributor bases (community codes). Such software often moves through different stages, from research idea and concept to prototype to having initial users to being a supported product with various role players. Our model and defined roles are intended to emphasize the need for standardizing the various stages, skills and resources in the lifecycle of research software, in order to improve research software and in turn, research.
\end{abstract}


\section{Introduction}

With the advance of research that uses computing, such as software-in-the-loop simulations, data modeling and analysis, and applied research applications, research software engineering (RSEng), the activities needed to create and sustain the software for such research have become increasingly omnipresent and complex, particularly for reusable open-source software packages, the type of software focused on in this paper. In the last decade, RSEng tasks have expanded beyond just programming and package releases, particularly as software engineering and open source / open science practices have changed. A Research Software Engineer (RSE) today may have to learn and implement Development and Operations (DevOps) practices, high performance computing (HPC), remote repository management, software security, software sustainability, and community outreach and management. More importantly for the typical researcher who develops software as part of their job, this work is often not included in their job description and has to be done in addition to their primary research work.

One example of this is Continuous Integration and Continuous Delivery (CI/CD), which benefits research projects via fast prototyping and testing of new hypotheses or solutions. This helps save time and resources in large-scale projects, as proof-of-concept software studies can be done early in the project lifecycle. This can reduce errors in the software implementation and testing stages of the project cycle. Space missions are an example where highly specialized research software is used for the simulation and testing of novel technology and its parameter optimization or risk analysis, before the development and launch of the spacecraft. 

Research software projects are typically developed and/or managed by researchers and not delegated to a software engineer (if available), as only the researcher working on a particular project may have the required domain-specific knowledge. The need for reproducibility and customizability may also lead researchers to decide to develop their own software tools, often as open source, even when a commercial option exists. Finally, institutional (university or research institute) policies on data confidentiality, open-source software use, and licensing also affect if and how a software engineer can contribute and whether a commercial tool can be used. 

Given that a majority of research software can only be initiated by domain-specific researchers, its development roadmap is usually constrained by the existing software competence of the developer, the time and milestone constraints of the project, or both. Most roadmaps start with a prototype/concept stage where the main idea(s) is designed, implemented, and tested by the prime developer. This requires the selection of relevant software libraries, algorithms, and data formats. The design plan itself may range from just a mental model to a flowchart or a software design document. Once the initial concept is implemented and modified to reach a minimal functional capacity, it becomes the first prototype. After several iterations and prototypes, ideally tested by a handful of developers/users, and once the prototype's fidelity is mature enough, the research software package or tool becomes a product that is ready to be shared with other project partners or institutes. This generalization falls into different research software models based on the type of project as discussed further in \S\ref{sec:stages}.

In the later stages of a project's development, as the complexity and dependencies increase, so does the need for varying developer skills and levels of expertise. Based on the resources available, this is handled differently in each project. A single-member team has to invest time in learning new skills for the advanced testing, infrastructure, or software release systems as well as community outreach and software licensing. If there are no experts available locally, trial-and-error rounds to find the optimal solution can take significant amounts of time, and if there is a strong time constraint, the first functioning solution that is discovered may be implemented with little regard to efficiency. Alternatively, to meet the demands of the growing research software, some teams grow from one to multiple members with varying responsibilities. Larger teams of 20 or more members can reduce time costs for learning new tools or skills by delegating new tasks to people with the appropriate skillsets. But with more people involved, it becomes important to have a long-term software management plan with frequent milestones and reviews based on the combined insights of research scientists and research software developers. To shed more light into the dynamics of these scenarios, we present three research software case studies in \S\ref{sec:projects} and how their development plans unfolded as the projects matured. Moreover, \S\ref{sec:roles} outlines another crucial aspect of the different developer roles that one or more people have to play based on the needs in the given project phase.

\section{Research Software Projects and Their Stages}\label{sec:stages}

Research software projects are generally planned and implemented for one of two reasons. Often, software is needed to examine a particular research question: a researcher has a specific question in mind, and in order to answer it, they have to assemble various resources, which could include theory, data, instruments, and software. When the needed software does not exist, it must be created, either from scratch or by adding to and/or assembling existing software. Once the software is created, the researcher may plan to keep it in-house, whether licensed as closed or open source, or they may plan to make it public and share it, perhaps providing support, perhaps trying to build a community of developers and maintainers around it, etc. This choice depends to some extent on the researcher's understanding of the needs of the larger community, their own professional goals, and how they choose to spend their available time. We call this \textbf{Type 1}.

In other cases, a researcher may see the need for a research package that will enable multiple researchers to examine a set of research questions. This researcher might be one of the people who wants to examine one or more of these questions, or they may be someone who primarily works on infrastructure. In this situation, the software package is intended to be used by multiple researchers from the start, but again it could be closed or open source, and again, building a community of developers and maintainers around the software is a possible aim. We call this \textbf{Type 2}.

Projects of both types can occur in multiple contexts: academia, industry, government laboratories, etc. How human resources (e.g., architects, developers, testers) are supported will vary, but in all cases, some team members commit some of their effort to the software, perhaps with their organizations providing internal funding, a funding agency providing a grant, or even the team members volunteering their time.

\subsection{Our Model}\label{sec:our_model}

Once the decision to start a research software project has been made by a project leader, the initial requirements or goals have been defined (and ideally documented), and there are resources to implement it, our experience with such projects has led us to think about their activity as a set of stages:

\textbf{Stage 1: Concept testing \& initial development}. There is an initial need to see if the idea is feasible: that software can be built to meet the defined requirements or goals. The work here is to test the items that are seen as perhaps not achievable, in terms of accuracy, performance, expressivity, etc. Once these items have been examined individually, a second part of this stage is to demonstrate that they can be put together into a minimal working system.

\textbf{Stage 2: Testing with initial users \& continued development}. After the idea has been proved, a minimal viable product (MVP) that at least one user can actually use and test must be built. For Type 1 projects, this initial user might be the researcher, while for Type 2 projects, it is one of the initial researchers for whom the software is being developed.

At this point, the software is minimally useful, and the initial development might be complete. Depending on the resources that were brought together for it, new resources might be needed for further development and further stages. For example, if the software was developed for a Type 1 case under a grant, this could be the point at which it is sufficient for the researcher to investigate the initial research question that needed this software.

\textbf{Stage 3: Expanded usage, support \& additional development}. In many cases, the MVP isn't the end of the software story; additional features are often needed to continue using the software in additional situations. For both Type 1 and 2 cases, this happens once the researcher meets their initial need and adds to the research questions they want to ask. For Type 2 cases, there is additional work needed in this stage to expand usage to new users who have new use cases and also to expand support as the number of users grows.

\textbf{Stage 4: Community usage, sustained maintenance \& support}. Once the software reaches maturity and fewer new features are needed, maintenance is still required to avoid software collapse~\cite{Hinsen}, including responding to bugs and keeping the software working as underlying software and hardware changes. In addition, for software developed for Type 2 cases, additional work is needed to support and possibly grow the user/developer/maintainer community, which can also happen in Type 1 cases where the software is shared.

While a software package may simply go through these stages in sequence a single time, it often is the case that software will need to return to a previous stage, as guided by the project leader. Software lifecycles have been studied in general, and for research software specifically~\cite{Yehudi}. These models include the concept of a challenge event, something that occurs that leads the project to move out of one state to another, including states where the software is no longer supported. Examples include new types of computing hardware, new algorithms or numerics, new discoveries in the domain, and the loss of funding or key staff for the project. While a software project that is Stage 4 might be able to handle adapting to a new hardware platform as part of its sustained maintenance, depending on the changes needed, this could also lead the project to return to an earlier stage. Some projects, in particular those that are used directly for scientific discovery such as simulation software, may co-exist in Stages 3 and 4 simultaneously.

\subsection{Other Models}\label{sec:other_models}

Categorization of research software has happened many times, often for slightly different purposes, leading to models that differ in turn.

In his work on software collapse, Hinsen~\cite{Hinsen} focused software dependencies, leading to a model with 4 layers: 1, non-scientific infrastructure such as operating systems and compilers and languages; 2, scientific infrastructure such as math and I/O libraries; 3, domain-specific tools and applications such as data analysis and modeling packages that represent common ideas in a discipline; and 4, project-specific software such as scripts, notebooks, and workflows designed to address a specific research problem.

The German Aerospace Center (DLR)~\cite{DLRmodel}, as a software producing organization, developed a model with 4 classes: 0, personal use and small scope and not planned for distribution outside of the local organization; 1, possible for non-developers to use and open to extension/development by external people; 2, having a defined development process and a plan for long-term development and maintenance; and 3, critical software with product characteristics.

The Australian Research Data Commons (ARDC), as a research software funder, considered the maturity of research software~\cite{ARDCmodel}. They focused on the fact that different activities are needed for each of the types of research software they identified: research data processes, developed by researchers, where ARDC is concerned about sharing and availability to support research integrity; novel methods and tools, developed by nascent research software engineers, where ARDC is concerned with the use of best practice software engineering to support research excellence and impact; and accepted and broadly used methods and models, developed by research software engineers, where ARDC is concerned with maintenance to enable a stable research infrastructure.

The European Virtual Institute for Research Software Excellence (EVERSE), as a research project trying to improve research software across projects and institutions, is developing a Research Software Quality Kit (RSQkit, \url{https://everse.software/RSQKit/}). This includes a three-tier view~\cite{EVERSE3}, which is based on the ARDC model, with the tiers being analysis code, prototype tools, and research software infrastructure.

Hasselbring et al.~\cite{Hasselbring} looks at software engineering and research software engineering and have developed an approach that has multiple axes to understand different research software characteristics for different purposes. One axis is ``role in research'', which includes proof-of-concept software and research infrastructure software as categories, similar to our types. The second axis is ``maturity'', which has research data processes, novel methods and models, and accepted methods and models as values, following the ARDC work.

Another model, from Katz, Jensen, and Barker~\cite{KJB}, uses a three-stage classification, created in the context of how projects are funded and how they are viewed by funders.
Prototype development refers to creating early-stage software, where initial concepts are transformed into functional prototypes, which corresponds to our Stages 1 and 2.
Enhancement of existing software involves improving or adding new features to already developed software, as well as maintenance and sustainment to keep the software operational, secure, and up-to-date, which corresponds to our Stages 3 and 4.
Infrastructure development relates to building foundational systems or platforms, upon which other tools and applications can be developed and executed, which is somewhat orthogonal to our stages and more related to our Type 2 projects.

\section{Software Project Examples}\label{sec:projects}

Here we describe projects we have worked on, which have led to our model for developer roles that we discuss \S\ref{sec:roles}.

\subsection{Parsl}

Parsl (\url{https://parsl-project.org})~\cite{Parsl} is a parallel scripting library that augments Python with simple, scalable, and flexible constructs for encoding parallelism, which allow Parsl to construct a dynamic dependency graph of components that it can then execute efficiently on one or many processors. Parsl has been developed by a team of computer scientists, and while they have in some cases used Parsl for their own research, particularly in machine learning, they did not develop it for themselves but for the larger researcher community, and thus, it is a Type 2 project.

Parsl is an intellectual descendant of Swift~\cite{Swift}, an earlier system that allowed scientists to compose scripts to orchestrate tasks (often applications) and their needed data management (task inputs and outputs) on distributed and parallel computing resources via language constructs using a C-like language, which was developed over many years in the 2000s and early 2010s, but never reached the number of users that its developers had thought it would. In the mid-2010s, the team considered how it might be improved, and if it was being started again at that time, what would be done differently than when it was originally developed. One answer was that it would make sense to use one of the languages that had become common in research computing, such as Python and R. Given this, the team proposed a project to improve Swift, with using these languages as major elements of the planned research and development.
The proposal led to an award from the US National Science Foundation in 2016, though at a smaller level than requested, and because of this, the team only focused on working with Python.

The initial question that the team addressed was: Is it possible to reimplement the ideas of Swift in Python? A developer worked over a few months to demonstrate that it was possible, and built some of the core functionality and some tests and examples. This was the Stage 1 (as described in \S\ref{sec:stages}) work: concept testing and initial development. At this point, the team renamed the project ``Parsl''. Parsl then proceeded into Stages 2 (testing with initial users \& continued development) and 3 (expanded usage, support \& additional development) before the funding award ended.

At this point, in 2021-2022, Parsl had a set of users, including end users and researchers who were using Parsl to build platforms that had their own end users, and turned its focus to sustainability. The Parsl team won two new grants to carry out this work, intended to allow it to enter Stage 4 (community usage, sustained maintenance \& support) and thrive there. As of 2026, Parsl has completed the work in these awards, and is in Stage 4, though it has an ongoing challenge of how to support the core maintenance work needed to sustain Parsl as a software project and community. The project has found that this requires dedicated resources, which is difficult for a project of Parsl's size (about 120 contributors, double that as of the start of Phase 4, and with an annual hybrid user meeting with about 80-100 attendees). 

\subsection{VENQS}

The VENQS software has two very different tools. Primarily, it has a satellite mission design library, of Simulink (code base in C++) and Matlab functions for Earth observation satellites, that has been developed by DLR and its research partners since 2005 (earlier in FORTRAN and C). It includes advance functions to include complex  gravitational and environmental forces that influence a satellite in each small timestep of its orbit. Secondarily, it has a VENQS desktop application (app) since 2021. Its development began when VENQS got its dedicated project funding at the DLR Institute of Satellite Geodesy and Inertial Sensing for six years with the objective to make the library more sustainable, robust, modular and error-free which in turn in a larger user community. 

The VENQS app provides users a list of cross-compatible functions based on the version of operating system, programming language and science library selected by them. It is developed to accelerate the dissemination of research software to new teammates or projects. In addition to a version control system (here, GitLab), VENQS manages the versioning, error-handling and inter-operability of its science modules separately for the build and testing stages (source code in the remote GitLab Runner) and for the released library at the user end (local system). It was developed to manage the VENQS library but is now being used for additional mission analysis modules. Henceforth, due to the stark difference in scope, we discuss the library and the desktop app separately. 

\begin{table*}[htbp!]
\centering
\caption{VENQS Management Comparison Prior to the Funding in 2021}
\begin{tabular}{| m{0.15\textwidth} | p{0.39\textwidth} | p{0.39\textwidth} |}
\hline
\textbf{Process} & \textbf{Initial Years (2005 to 2021)} & \textbf{With RSE Tools/Models (2022 - present)} \\
\hline
Release pipelines & 1--4 weeks; 1--2 months if other projects have urgent deadlines & 1–-7 days \\
\hline
Error handling & Errors detected at later phases of dev pipeline or by users; resource-intensive and complicated set-up for a new user & Most errors detected at unit level or earlier phases and resolved quickly; fast and efficient set-up of new simulations \\
\hline
Review intervals & 2 to 12 months upon reaching critical project milestones & Monthly sprints under a modified Scrum for RSE \\
\hline
Risk analysis \& PMM & Difficult, time-intensive and inconsistent over long-term & Easier with DLR Software Application Class Checklists and RSE roles \\
\hline
Knowledge mgmt &
Utility of expertise across projects or library modules time-costly or absent; documentation updated irregularly &
Problem-solving and inter-disciplinary collaboration improved; documentation automated \\
\hline
\end{tabular}
\label{tab:venqs_management}
\end{table*}

The VENQS library, a Type 1 research software (as defined in \S\ref{sec:stages}) is currently in Stage 3 as defined in \S\ref{sec:our_model}. It grew whenever funding was available and the relevant employees and doctoral students contributed modules that they developed for their projects/studies. Later, it became useful to advance its development for external project partners for future satellite mission studies. With dedicated funding since 2021, 5-7 DLR researchers have developed and improved it as part of the institute's satellite modeling and management toolchain~\cite{VenqsToolchain} for several internal and external projects. Its software infrastructure and maintenance workflows are well established and mostly automated with the help of GitLab CI/CD tools~\cite{VENQS} and best practices from RSE, devOps, database management and agile software engineering (Table \ref{tab:venqs_management}). Hence, they are easily adaptable to new projects in the DLR GitLab domain where project owners need to be other DLR employees. In the future, it is hope to be made partially open-source based on time and resources.

The VENQS App is Type 2 research software as it addresses a general problem faced in RSEng for complex simulations, where initial parameters and workflows can change across local clones of git repositories as different team members study parameter or scope changes, resulting in multiple initialization and simulation files, often with confusing and generic names. This adds time and complexity when setting up a simulation on another system, specifically in resolving dependency and interface discrepancies during its compilation or use. To tackle this knowledge management problem across multiple GitLab projects, a DLR employee was assigned to develop the desktop app. It is intended for a new project or a new member in an existing project to save time in the initial set-up and easily download simulation modules for new simulation workflows. 

In Stage 1, it had a minimal GUI with four steps - select role (User or Contributor); log into the GitLab repository; select the version for the programming language, OS and library, and;  select modules to be downloaded. However, the backend and frontend directory structure needed standardization for code sustainability. At the end of Stage 1, a minimal viable product (MVP) of the VENQS app was available to download the available simulation library packages. 

In Stage 2, the app allowed simultaneously access of multiple repositories to download modules from each in parallel. As this feature was not foreseen earlier, it triggered a major redesign with a new wave of change requests and bug fixes. Upon completion, a project (stored in a separate repository) with another DLR institute was used for testing. Furthermore, the software infrastructure and pipelines were made more agile and robust. This resolved operational challenges and loss of tacit knowledge due to a pause in app development (from resource bottlenecks), an on-boarding of new members or handover from exiting employees.

The VENQS App is now in Stage 3 (expanded usage, support \& additional development). The Contributor role has been developed and enables the creation of a new module with a template, cloning a module's source code, and automatic creation of metadata files.  Meanwhile, for software management, the CI/CD pipelines are set up for development, testing, documentation, and release of the app and new packages. In parallel, the usage within DLR institutes is growing giving rise to the expansion of code maintenance and user support. 

The DLR research software model~\cite{DLRmodel} defines VENQS in Application Class 2. Although the team hopes to publish the app and make it public in the near future, we also need to work on other projects. Hence, the future project timeline is limited by the priorities in other projects and limited funding and resources available for research software in European research institutions. The dedicated project for VENQS ends in 2028; after that, development will rely on a new project, yearly or 3-year budget plans (influenced by a growing demand of VENQS). Despite the challenges, the software, its management and infrastructure have grown with RSE framework and tools.

\subsection{FLASH/Flash-X}

FLASH (\url{https://flash.rochester.edu/site/flashcode.html})~\cite{dubey2009extensible} is a multiphysics software system for a class of simulations that have partial differential equations with finite-volume or finite-difference discretizations as their primary mathematical model. A newer version of the code is Flash-X (\url{https://flash-x.org/})~\cite{dubey2022flash}, although FLASH still remains in use in some domains. FLASH was developed by a cross-disciplinary team that included astrophysicists, computational mathematicians, computational scientists, and computer scientists. The history of the code is somewhat unusual because from the outset it was required to be able to simulate several different phenomena, and be usable by several scientists for diverse use cases. Additionally, it had a minimum set of infrastructure and physics capabilities requirements before it could be used by those scientists. Furthermore, a decision had been made to release the code to the community as soon as it became usable for some meaningful simulations. 

Instead of developing every feature needed from scratch, the team at Stage 1 opted to use existing software that already had at least one of the features from the required minimum set.
Concept testing was not about development; instead, the question was whether  codes developed largely by researchers who were both users and developers, with widely differing coding practices and design choices, could be made to work together.  At this stage the team was largely the user/developers of the original legacy codes, as well as  collaborating developers who then had a fairly limited role: helping with performance and visualization tools, instead of being members of the core development group. The team stitched these codes together in a flexible and extensible way by devising what is effectively a domain-specific configuration language interpreted by a Python tool. 

The code was being developed in an interdisciplinary research center, therefore, plenty of users who could exercise the code were available from the beginning. The driving motivation was science, so priority was to make the code production ready as soon as possible. In that sense FLASH in early stages was a Type 2 code. Stage 2 saw several simulations run by the scientists at the center, some for verification and validation and some for research. Those for verification later became part of a test suite that still includes several of these tests. The code was publicly released soon after internal users had success with their simulations. 
At this point the development transitioned to Stage 3 with many users also wishing to add physics capabilities to the code.

The original amalgamation, although successful initially, was also a hindrance to extensibility. 
It took two iterations of deeply intrusive refactoring over a period of 5 years for a tangible architecture of the code to emerge. The constitution of the team, and the roles of the team members changed by the time the first iteration of refactoring was begun soon after the first official release. 
Deep intrusive refactoring required rigorous verification, hence the first refactoring stage saw formalization of code testing. 
As the code user base grew, the need for more research programmers and software developers also grew, such that by the time the second major refactoring was undertaken the coding team was a distinct sub-team within the overall collaboration. At this stage the project needed development code to co-exist with production code because the refactoring was expected to take 2-3 years, and scientific work using the code could not stop during this phase. To enable this, new roles and tools emerged – to confirm that new code adhered to the coding standards, that the failed tests were investigated and developers responsible for the failure were informed, that code contributions were properly documented, etc. 

\begin{figure}[htbp]
    \centering
    \includegraphics[width=0.45\textwidth]{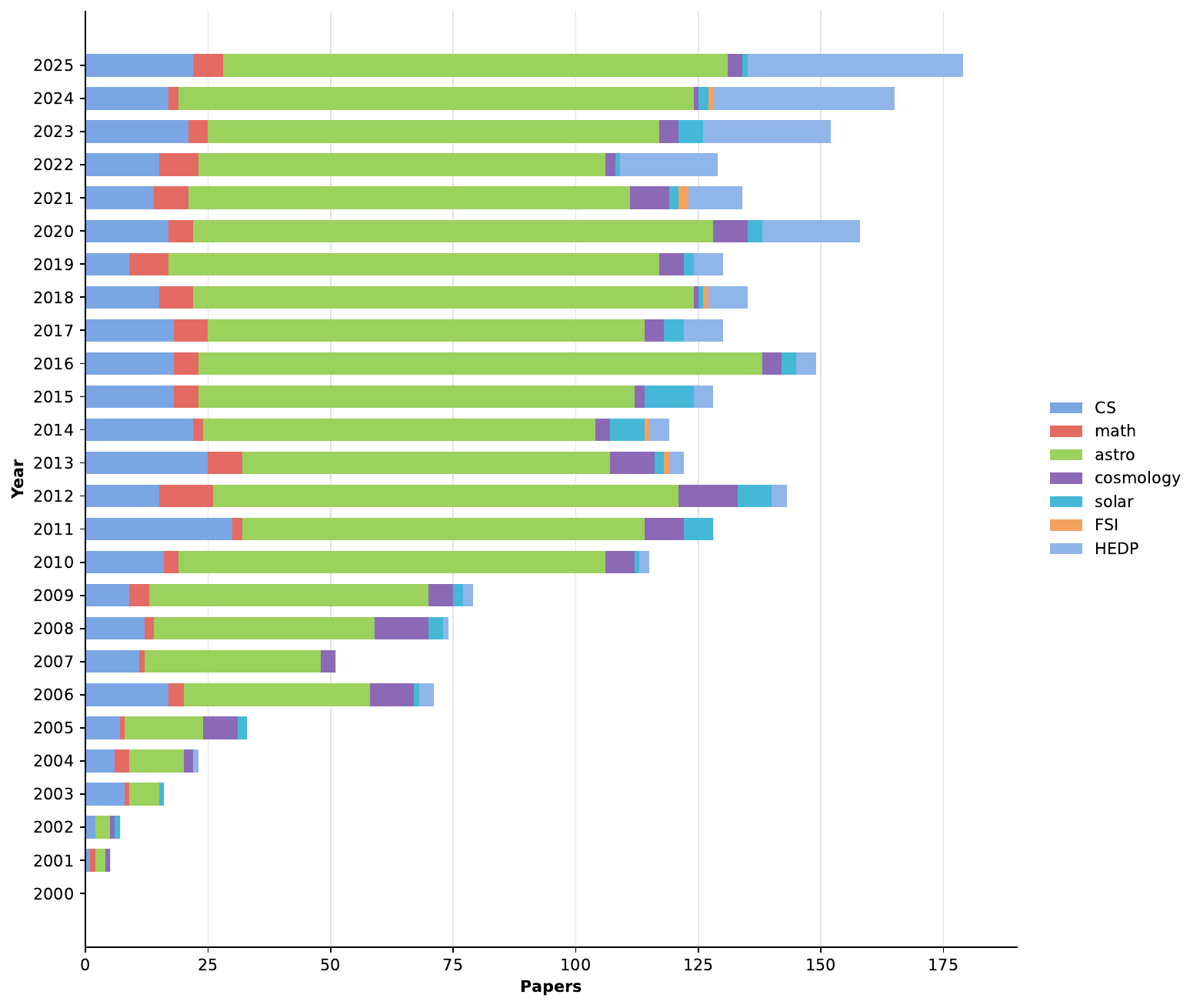}
    \caption{FLASH/Flash-X citations by different science communities, indirectly indicating the level of adoption of the code}
    \label{fig:citations}
\end{figure}

FLASH remained a stable and well-used code in Stage 4 for nearly 10 years though it continued to grow rapidly in physics capabilities, expanding its reach to new science domains~\cite{dubey2014evolution}. Figure \ref{fig:citations} shows the growth and adoption by diverse communities in terms of citations of core FLASH/Flash-X papers in different disciplines. Therefore, it never became a purely Stage 4 code – in a way it was also always a Stage 3 code because of capabilities growth. The research programmers and software developers  were responsible for the day-to-day maintenance, and also for upgrading the infrastructure to accommodate the demands of new physics, and integrating, testing, documenting and releasing new capabilities.   The code was revised and transformed into Flash-X in the last few years, after software engineering for science was more widely adopted as a concern beyond and different from that of enterprise software engineering. The development of Flash-X was motivated in part by the rapidly expanding use of accelerators in high-performance computing (HPC) platforms and in part by the demands placed on the code architecture by higher fidelity simulations. 

In some ways the development of Flash-X repeated the cycle of stages, except this time the concept testing was computer science oriented because of the need for a higher degree of composability, and reliance upon abstractions to shield the numerical sections of the code from the contortions necessary to make them run efficiently on diverse architectures. The latter necessitates inclusion of research programmers with deep knowledge of programming models and hardware architecture in the team. Thus the development and maintenance of the code infrastructure now requires that there is at least one team member with skills in coding for each of the accelerators (offloading and launching computations), the ability to use tools for verifying no race conditions and deadlocks, managing testing for correctness and performance, etc. 

As mentioned earlier in the paper, the practices that evolved in the wider software engineering are relevant and useful but not always directly applicable. Thus, practices such as CI/CD help, but do not replace the need for other modes of verification that are necessary in scientific software. For codes like Flash-X, CI/CD is more of a sanity check rather than an effective testing mechanism because  test suites that provide reasonable coverage for such codes can take several  hours to run, which is longer than a typical CI/CD pipeline can support.

\section{Developer Roles}\label{sec:roles}

Based on our experience with the projects described above, here we propose a set of developer roles. We then compare these roles with those that others have previously proposed. In addition to these roles, the project's leader(s) and governance are important to the project's long-term success.

\subsection{Our Model}

We have observed four types of developers (see Table~\ref{tab:table1}). 
Defining the interface to these developers is a key challenge for sustainability of this project, as ideally, they will become committed to its success as important to their own project’s.

\begin{table*}[htbp]
\vspace*{4pt}
\caption{Types of developers, their characteristics, and their relationship to research software phases}
\begin{tabular}{|p{1.4cm}|>{\raggedright}p{2.2cm}|>{\raggedright}p{2.1cm}|>{\raggedright}p{3.0cm}|>{\raggedright}p{2.5cm}|>{\raggedright\arraybackslash}p{4.3cm}|}
\hline
      
      \textbf{Type} & \textbf{Description} & \textbf{Focus} & \textbf{Stage(s)} & \textbf{Skills} & \textbf{Comments}\\
\hline

      Research programmer
      & A researcher who can prototype ideas in code to prove they are/aren't feasible
      & What this software can do, more than how users will use it
      & 1, and also 2, 3, 4 - mostly in the Initial development, and also for new features in later stages
      & Could be an RSE, student, or researcher/developer
      & Essential to bootstrap new research software project, develop \& test initial ideas; might take shortcuts that harm project’s later sustainability (adding technical debt) \\
\hline

      Software developer
      & A developer of  professional-class research software
      & This software itself and its users
      & 2, 3, 4 - Important to have involved in all but the initial stage, where process may impede fast innovation
      & Ideally an RSE, could be a researcher/developer (with solid RSEng skills)
      & Dedicated to increasing the utility and manageability of the software; automating pipelines in its DevOps; making it clean \& robust; increasing simplicity, modularity, compatibility, future maintainability; reducing technical debt \\
\hline

      User/ \mbox{developer}
      & A scientist or disciplinary researcher who also adds features relevant to their work
      & Their own use of the software for their own research
      & 2, 3, 4 - All but the initial stage
      & Ideally a researcher or software developer who has solid RSEng skills
      & Typically write code elsewhere for their real (research) job; not dedicated to the project's development, but a power user of the project who can understand bugs and fix them; may take shortcuts that harm project’s future sustainability \\
\hline

      Collaborating Developer
      & A developer responsible for a collaborative project
      & Their software projects works with or is “part of” this project
      & 3, 4 - most helpful after the project has become initially proven and has demonstrated some success
      & Likely an RSE or a researcher/developer (with solid RSEng skills)
      & In their own project, can be any other developer type; may follow different coding/software engineering style, potentially leading to integration and culture challenges  \\
\hline

\end{tabular}
\label{tab:table1}
\end{table*}

First, when new software must be proven feasible, such as in Stage 1 of new projects and the other stages of existing software, a Research Programmer who can quickly turn ideas into working code is essential. They may not be concerned with software ``niceties'' such as documentation, user interface, etc., and might take shortcuts that harm project’s later sustainability (adding technical debt). This person could be an RSE, research student, or researcher/developer.

Next is the traditional Software Developer, ideally an RSE or someone with solid RSEng skills, who develops professional-class research software with a focus on the software itself and its users. This role is vital for all but the initial stage of the project, where too much ``process'' may impede the fast innovation that is then needed. The software developer is dedicated to making the software as useful as possible, making it clean and beautiful, increasing simplicity, compatibility, and future maintainability, and reducing technical debt.

Once the software has users (after Stage 1), a User/Developer may become involved. This is typically a scientist or disciplinary researcher who focuses on their own usage of the software (sometimes called a power user), and also has good enough RSEng skills that they can add features relevant to their work and can understand bugs and fix them, particularly if they affect their own usage. They typically write code elsewhere for their real (research) job and are not dedicated to the project's development, and thus, may take shortcuts that harm this project’s future sustainability.

Finally, if the project interacts with other software, which is typically the case, particularly after the project has become initially proven and has demonstrated some success (Stages 3 \& 4), a person responsible for such other software, called a Collaborating Developer, will also get involved in this project. In their own project, they can be any other developer type, though they typically again have solid RSEng skills, and they will typically follow the coding/software engineering style for their project, which can lead to integration and culture challenges if it is different than for this project. Their focus is on their software working with or being “part of” this project, and defining the interface to these developers is a key challenge for sustainability, as ideally, they will become committed to this project's success as being important to their own project’s success.

\subsection{Other Work}

Literature on understanding research software software processes is relatively sparse. Grannan et al.~\cite{Grannan} is among the oldest studies that attempted to systematically study the development profile and software processes in several long-lived HPC community code. The study included both open-source and non-open-source codes and used a combination of repository mining, development team interviews, and usage and publication statistics for analysis. The study found that software engineering practices in computational science were at an inflection point where more teams were allocating more resources for improving software practices, deeming it essential to support effective scientific collaboration around software and also to ensure the integrity of scientific results. The study was part of the US Department of Energy's Exascale Computing Project, which was instrumental in consolidating the advances in research software over the previous decades into well developed and maintained scientific instruments.

Jung et al.~\cite{Jung} is another example of a study of scientific software processes, specifically for ocean modeling. This study also used interviews, which led to insights about the work and roles of scientists and engineers in this field. The roles they found, some of which overlap the roles we have found, are: data scientist; scientific modeler (partially overlapping our user/developer role); model developer (overlapping our research programmer role); modeling RSE, infrastructure RSE, and Gatekeeper (overlapping our software developer role), and Executive. There is also some overlap between their modeling RSE and our collaborating developer role. Overall, their perspective is somewhat different than ours. They also found a set of processes, specific to ocean modeling, that include modeling, data comparison, integrate into upstream model, maintenance, and infrastructure extension. These processes are both more detailed then and somewhat orthogonal to our four stages, and are somewhat specific to ocean modeling. 

Both Zhang et al.~\cite{Zhang} and Liu et al.~\cite{Liu} have recently sought to understand open source developers, of Rust, a relatively new programming language which has a mix of paid and unpaid contributors, and of open source machine learning libraries, respectively. Zhang et al. found that ``core paid developers tend to contribute more frequently; commits contributed by one-time paid developers have bigger sizes; peripheral paid developers implement more features; and being paid plays a positive role in becoming a long-term contributor.'' Their classification of developers into paid vs volunteer, core vs peripheral, and recent vs long-term do not map particularly well to our roles, but some of the lessons they learned may be applicable to our roles as well. Liu et al. also differentiated between core and peripheral contributors and worked to understand how this was related to workload composition, work preferences, technical importance, and ML-specific vs SE contributions. Neither group studied the background of the developers or attempted to correlate their work with the phase of the project being studied.

\section{Discussion}

The utility of our research software model, defined in \S\ref{sec:stages}, has been demonstrated by applying it to three independent research software in \S\ref{sec:projects}. We have also studied models that have been proposed across the research community worldwide in \S\ref{sec:other_models}. These models are either based on a categorization of the types of infrastructures (database, software, scientific, non-scientific or tools) or the usage of the software applications (individual, internal, external, community). Our model is based on a combination of scope, matching the latter case, as well as maturity, most closely matching the model from Hasselbring et al., though we simplify maturity into 4 stages rather than 10 TRL levels. We believe that this is more natural for research software, and it helps to make the software comprehensible at any stage for the developers as well as the stakeholders, management, and users. Our model also helps to plan the resources needed for the development of the various levels of the software architecture. The model's stages also align sequentially with the development timeline, unlike other models. Consequently, it helps in planning for the different skills and expertise that are needed as the software advances from one stage to another. This involves either hiring new members or training existing team members in new fields of software such as CI/CD, high performance computing clusters, remote servers management and maintenance, etc. 

Our experience with Parsl, VENQS, and FLASH/Flash-X shows that having awareness and adapting existing research software models also prevents teams from overlooking work elements that are imminent but not any team member’s immediate priority. For instance, for VENQS, having a checklist for the qualification of the software and library for the various application classes as defined by DLR helped to plan future milestones with tasks that were not in the team’s task list. Nonetheless, development may not always follow as designed. Based on available funding and resources, software may return to a previous stage; development can be an iterative process and require some re-coding. VENQS reached Stage 3 in terms of expanded usage and development by new contributors for the science library. But its testing was limited to in-line testing until a second developer was hired due to the urgency of the usage of the desktop application for the current pool of users. With the growth of the team, the development went back to Stage 2 for the development of test pipelines and test coverage reports with just a few internal users as mock users to verify the new developments.

Changes in underlying software and hardware can also lead to such a regression. In some sense, this is true of both Parsl and FLASH. At a high level, as previously mentioned, Parsl is a descendant of Swift, Stage 4 software with very similar goals, that occurred because of the growth of Python as a language for scientific computing, and Flash-X is a descendant of FLASH, which needed a fundamental change to its architecture to become better able to adapt to increasingly more heterogeneous hardware and demands of higher fidelity science enabled by more capable hardware. As mentioned earlier,  some software such as simulation software can  exist in Stages 3 and 4 simultaneously. Research software like this exists for exploration rather than to provide a specific service or support. As such, it continually evolves with discoveries in its science domain, and also with advances in applied mathematics and computational science. Almost every instance of its use involves augmentations and customizations, which often make their way back into the core source. 

We believe the software phases we've described capture important information about the development of the three projects we've discussed, and that they apply generally to most research software. Although the roles described in \S\ref{sec:roles} also apply to the projects, they are  still somewhat high-level. In particular, they do not fully capture the nuances of software that is constantly evolving. For example, they accurately capture information for Parsl and for VENQS, but they don't completely match the history of FLASH. We suspect that this is because there is fairly wide variability in a number of characteristics of research software and that some support an initial user-developer instead of an initial research programmer. Such characteristics may include 
1) software that is disciplinary (e.g., physics-focused) vs. general tools,
2) software that starts with existing code vs. software that starts from scratch, and
3) software where a great deal of development is needed before the software provides any useful functionality vs. software that is easy to start developing, with some initial useful functionality that happens quickly, previously discussed as a software development curve~\cite{SoftDevCurve},
More detailed study of a wider variety of  research software examples is needed to understand the impact of these differences.

Overall, we think that a model that includes three different aspects is likely needed, to cover the usage of the software, its maturity, and also its type. We don't believe that any of the existing models fully do this. Our model improves upon the existing models but more work is needed: a model based on a combination of the model from Hasselbring et al. and ours is likely the next step.

\section{Conclusions}

In this paper, we've defined a model for research software project phases based on the usage of the software, and after demonstrating the model with three different software projects, defined four types of software developers, and attempted to tie these types to the project phases, using the three projects. This was based on our personal knowledge of these three projects and their history. As discussed above, we are confident that our model of phases is useful, and that our types of developers are correct, but we believe that additional work is needed to study them together, and that there is likely an additional factor that needs to be combined to develop a truly general mapping between research software projects and developer types.

To do this, we need to study additional research software projects. The work we have done to get to this point is very human-intensive, and examining possible hidden factors and then testing them in the context of real research software projects will be even more difficult and time-consuming. Future work thus should include attempts to automate this process, perhaps using machine learning applied to software, documentation, and repositories. We would seek to automate, or at least make more quantitative, three types of assessment: that of a project in a stage (or history of stages), the roles of developers in a project, and the roles of a developer over time. However, we don't believe all relevant information is available to either train a model or to use a trained model on, and so, at least some difficult human effort will be needed.

\section{Acknowledgments}
DSK thanks the Swift and Parsl teams, specifically Mike Wilde, Yadu Babuji, Ben Clifford, and Kyle Chard. SC thanks Dr. Stefanie Bremer, the VENQS Team, Dr. Hauke Müntinga, and Tobias Schlauch for their support and valuable contribution. AD thanks the FLASH and Flash-X teams, specifically Klaus Weide, Katherine Riley, Katie Antypas.

\def\refname{References}
\bibliography{references.bib}{}

@article{Hinsen,
  title = {Dealing With Software Collapse},
  volume = {21},
  ISSN = {1558-366X},
  number = {3},
  journal = {Computing in Science \& Engineering},
  publisher = {Institute of Electrical and Electronics Engineers (IEEE)},
  author = {Hinsen,  Konrad},
  year = {2019},
  month = may,
  pages = {104–108},
  doi={10.1109/MCSE.2019.2900945}
}

@article{Yehudi,
  doi = {10.14279/ECEASST.V85.2693},
  author = {Yehudi,  Yo and Cashman,  Mikaela and Goedicke,  Michael and Hasselbring,  Wilhelm and Katz,  Daniel S. and M\"{u}ller,  Sebastian and Goble,  Carole and Jay,  Caroline},
  title = {Research Software Lifecycles and Stages},
  journal = {Electronic Communications of the EASST},
  volume = {85},
  issue = {Electronic Communications of the EASST,  Vol. 85 (2025): deRSE25 - Selected Contributions of the 5th Conference for Research Software Engineering in Germany},
  publisher = {Electronic Communications of the EASST},
  year = {2025}
}

@article{DLRmodel,
  doi = {10.5281/zenodo.1344612},
  author = {Schlauch,  Tobias and Meinel,  Michael and Haupt,  Carina},
  title = {{DLR} Software Engineering Guidelines},
  journal = {Zenodo},
  year = {2018}
}

@article{ARDCmodel,
  doi = {10.5281/zenodo.4940274},
  author = {Honeyman,  Tom and Treloar,  Andrew},
  title = {A National Agenda for Research Software},
  journal = {Zenodo},
  year = {2021}
}

@article{Hasselbring,
  title = {Multidimensional Research Software Categorization},
  volume = {27},
  ISSN = {1558-366X},
  number = {2},
  journal = {Computing in Science \& Engineering},
  publisher = {Institute of Electrical and Electronics Engineers (IEEE)},
  author = {Hasselbring,  Wilhelm and Druskat,  Stephan and Bernoth,  Jan and Betker,  Philine and Felderer,  Michael and Ferenz,  Stephan and Hermann,  Ben and Lamprecht,  Anna-Lena and Linxweiler,  Jan and Prat,  Arnau and Rumpe,  Bernhard and Sch\"{o}ning-Stierand,  Katrin and Yang,  Shinhyung},
  year = {2025},
  month = apr,
  pages = {59–68},
  doi={10.1109/MCSE.2025.3555023}
}

@article{KJB,
  title = {Understanding and advancing research software grant funding models [version 2; peer review: 2 approved, 3 approved with reservations]},
  volume = {5},
  ISSN = {2732-5121},
  doi = {10.12688/openreseurope.20210.2},
  journal = {Open Research Europe},
  publisher = {F1000 Research Ltd},
  author = {Katz,  Daniel S. and Jensen,  Eric A. and Barker,  Michelle},
  year = {2025},
  month = jul,
  pages = {199}
}

@misc{EVERSE3,
  title={Three tier model},
  author={EVERSE},
  year={2024},
  url={https://web.archive.org/web/20241108010946/https://everse.software/RSQKit/three_tier_view}
}

@inproceedings{Parsl,
  series = {HPDC ’19},
  title = {Parsl: Pervasive Parallel Programming in {P}ython},
  doi = {10.1145/3307681.3325400},
  booktitle = {Proceedings of the 28th International Symposium on High-Performance Parallel and Distributed Computing},
  publisher = {ACM},
  author = {Babuji,  Yadu and Woodard,  Anna and Li,  Zhuozhao and Katz,  Daniel S. and Clifford,  Ben and Kumar,  Rohan and Lacinski,  Lukasz and Chard,  Ryan and Wozniak,  Justin M. and Foster,  Ian and Wilde,  Michael and Chard,  Kyle},
  year = {2019},
  month = jun,
  pages = {25–36},
  collection = {HPDC ’19}
}

@article{Swift,
  title = {Swift: A language for distributed parallel scripting},
  volume = {37},
  ISSN = {0167-8191},
  doi = {10.1016/j.parco.2011.05.005},
  number = {9},
  journal = {Parallel Computing},
  publisher = {Elsevier BV},
  author = {Wilde,  Michael and Hategan,  Mihael and Wozniak,  Justin M. and Clifford,  Ben and Katz,  Daniel S. and Foster,  Ian},
  year = {2011},
  month = sep,
  pages = {633–652}
}

@article{VENQS,
  doi = {10.14279/ECEASST.V85.2713},
  author = {Chand,  Suditi and Pfannenstiel,  Mike and Bremer,  Stefanie},
  title = {Implementation of {DevOps} with {Gitlab CI/CD} for the Management of a Large Satellite Simulation Software},
  journal = {Electronic Communications of the EASST},
  volume = {85},
  issue = {Electronic Communications of the EASST,  Vol. 85 (2025): deRSE25 - Selected Contributions of the 5th Conference for Research Software Engineering in Germany},
  publisher = {Electronic Communications of the EASST},
  year = {2025}
}

@InProceedings{VenqsToolchain,
  author     = {Chand, Suditi and Adam, Fabian and Bremer, Stefanie and Müntinga, Hauke and Wassermann, Noa},
  booktitle  = {23rd IAA Symposium on Building Blocks for Future Space Exploration and Development},
  title      = {A Modeling Software Toolchain for Advanced Satellite Mission Design and Management},
  year       = {2025},
  pages      = {365--371},
  publisher  = {International Astronautical Federation (IAF)},
  series     = {IAC 2025},
  doi        = {10.52202/083093-0037}
}

@article{Grannan,
  title = {Understanding the landscape of scientific software used on high-performance computing platforms},
  volume = {34},
  ISSN = {1741-2846},
  doi = {10.1177/1094342019899451},
  number = {4},
  journal = {The International Journal of High Performance Computing Applications},
  publisher = {SAGE Publications},
  author = {Grannan,  A and Sood,  K and Norris,  B and Dubey,  A},
  year = {2020},
  month = jan,
  pages = {465–477}
}

@article{Jung,
 title = {Software development processes in ocean system modeling},
  volume = {13},
  ISSN = {1793-9615},
  doi = {10.1142/s1793962322300023},
  number = {02},
  journal = {International Journal of Modeling,  Simulation,  and Scientific Computing},
  publisher = {World Scientific Pub Co Pte Ltd},
  author = {Jung,  Reiner and Gundlach,  Sven and Hasselbring,  Wilhelm},
  year = {2022},
  month = apr 
}

@article{Liu,
  title = {Understanding Open Source Contributor Profiles in Popular Machine Learning Libraries},
  volume = {35},
  ISSN = {1557-7392},
  doi = {10.1145/3747347},
  number = {3},
  journal = {ACM Transactions on Software Engineering and Methodology},
  publisher = {Association for Computing Machinery (ACM)},
  author = {Liu,  Jiawen and Zhang,  Haoxiang and Zou,  Ying},
  year = {2026},
  month = feb,
  pages = {1–59}
}

@inproceedings{Zhang,
  author = {Zhang, Yuxia and Qin, Mian and Stol, Klaas-Jan and Zhou, Minghui and Liu, Hui},
  title = {How Are Paid and Volunteer Open Source Developers Different? {A} Study of the {R}ust Project},
  year = {2024},
  doi = {10.1145/3597503.3639197},
  booktitle = {Proceedings of the IEEE/ACM 46th International Conference on Software Engineering},
  articleno = {195},
  numpages = {13},
  location = {Lisbon, Portugal},
  series = {ICSE '24}
}

@article{SoftDevCurve,
  title = {Introducing the Software Development Curve},
  doi = {10.59350/jnp2y-cwa32},
  journal = {Front Matter},
  author = {Katz,  Daniel S.},
  year = {2021},
  month = may 
}

@article{dubey2014evolution,
  title={Evolution of {FLASH}, a multi-physics scientific simulation code for high-performance computing},
  author = {Dubey,  Anshu and Antypas,  Katie and Calder,  Alan C and Daley,  Chris and Fryxell,  Bruce and Gallagher,  J Brad and Lamb,  Donald Q and Lee,  Dongwook and Olson,  Kevin and Reid,  Lynn B and Rich,  Paul and Ricker,  Paul M and Riley,  Katherine M and Rosner,  Robert and Siegel,  Andrew and Taylor,  Noel T and Weide,  Klaus and Timmes,  Francis X and Vladimirova,  Natasha and ZuHone,  John},
  journal = {International Journal of High Performance Computing Applications},
  publisher = {SAGE Publications},
  volume={28},
  number={2},
  month=oct,
  pages={225--237},
  year={2014},
  ISSN = {1741-2846},
  doi={10.1177/1094342013505656}
}

@article{dubey2022flash,
  title={{Flash-X}: A multiphysics simulation software instrument},
  author={Dubey, Anshu and Weide, Klaus and O’Neal, Jared and Dhruv, Akash and Couch, Sean and Harris, J Austin and Klosterman, Tom and Jain, Rajeev and Rudi, Johann and Messer, Bronson and others},
  journal={SoftwareX},
  volume={19},
  pages={101168},
  year={2022},
  publisher={Elsevier},
  doi={10.1016/j.softx.2022.101168}
}

@article{dubey2009extensible,
  title={Extensible component-based architecture for {FLASH}, a massively parallel, multiphysics simulation code},
  author={Dubey, Anshu and Antypas, Katie and Ganapathy, Murali K and Reid, Lynn B and Riley, Katherine and Sheeler, Dan and Siegel, Andrew and Weide, Klaus},
  journal={Parallel Computing},
  volume={35},
  number={10-11},
  pages={512--522},
  year={2009},
  publisher={North-Holland},
  doi={10.1016/j.parco.2009.08.001}
}

\end{document}